\documentclass[conference]{IEEEtran}
\usepackage{enumitem}
\usepackage{cite}
\usepackage{amsmath,amssymb,amsfonts}
\usepackage{algorithmic}
\usepackage{graphicx}
\usepackage{textcomp}
\usepackage{xcolor}
\usepackage{url}
\begin{document}

\title{Long-Term Memory as a Database Workload: Foundations, Systems, and Research Frontiers}

% \author{\IEEEauthorblockN{Author Names}
% \IEEEauthorblockA{Affiliations\\
% Email addresses}
% }

\author{
    \IEEEauthorblockN{
        Yu Wang\IEEEauthorrefmark{1}, 
        Bowen Qin\IEEEauthorrefmark{2}, 
        Xinle Wu\IEEEauthorrefmark{2}, 
        Yao Lu\IEEEauthorrefmark{2}, and
        Jiaheng Lu\IEEEauthorrefmark{1}
    }
    \IEEEauthorblockA{
        \IEEEauthorrefmark{1}Department of Computer Science, University of Helsinki, Helsinki, Finland\\
        Email: yu.wang@helsinki.fi, jiaheng.lu@helsinki.fi
    }
    \IEEEauthorblockA{
        \IEEEauthorrefmark{2}School of Computing, National University of Singapore, Singapore\\
        Email: qin.bowen@u.nus.edu, xinlewu@nus.edu.sg,
        yao@nus.edu.sg
    }
}

\maketitle

\begin{abstract}
Long-running AI agents and large language model (LLM) based systems require persistent, evolving memory that spans sessions and interactions over time. This tutorial proposes and reviews the current long-term memory systems as a workload for multiple database systems (i.e. polyglot persistence systems). In particular, we propose to handle the storage and processing of long-term memories with five database paradigms, including knowledge graph databases, multi-model databases, spatiotemporal databases, probabilistic databases, and streaming databases. There are six tasks for long-term memory management, including consolidation, indexing, updating, compression, forgetting and retrieval. We discuss how to solve these six challenges of long-term memory with the five database systems. This tutorial will demonstrate two systems to show how to develop a polyglot database system to implement long-term memory. The tutorial targets researchers and practitioners who are interested in the synergy between AI agent memory and data management.
\end{abstract}

\section{Introduction}
The emergence of long-running AI agents and large language models (LLMs) has brought long-term memory to the forefront of data management research~\cite{zhangSurveyMemoryMechanism2025,zhongMemoryBankEnhancingLarge2024}.
Unlike traditional question-answering systems that operate within a single session, these agents must maintain and revise information across sessions, learning from interactions over time.

\begin{figure}[ht]
  \centering
  \includegraphics[width=0.85\linewidth]{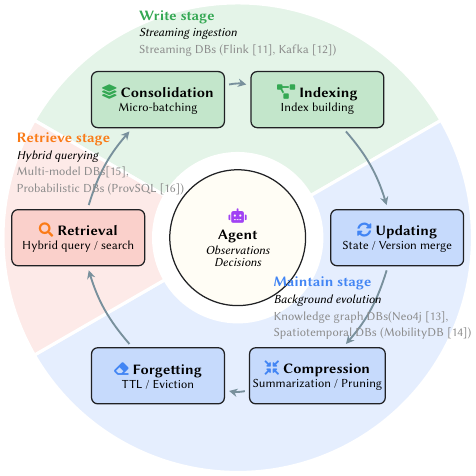} 
  \caption{The Write-Maintain-Retrieve paradigm of long-term agent memory, with six memory operations distributed across three stages.}
  \label{fig:memory-cycle}
  \nocite{carboneApacheFlinkStream2015}
  \nocite{krepsKafkaDistributedMessaging2011}
  \nocite{robinsonGraphDatabasesNew2015}
  % \nocite{kulkarniTemporalFeaturesSQL2012}
  \nocite{zimanyiMobilityDBMobilityDatabase2020}
  \nocite{luMultimodelDatabasesNew2020}
  \nocite{senellartProvSQLProvenanceProbability2018}
\end{figure}

Current AI systems largely evaluate correctness on a record-by-record basis. However, long-term agent memory represents a new data-management workload whose correctness depends instead on state trajectories~\cite{zhangSurveyMemoryMechanism2025}. To capture this, we organize the memory lifecycle into three stages: Write, Maintain, and Retrieve (Figure~\ref{fig:memory-cycle}), which encompass six operations: Consolidation, Indexing, Updating, Compression, Forgetting, and Retrieval~\cite{wuHumanMemoryAI2025a, heHumanInspiredPerspectivesSurvey2026a, zhangSurveyMemoryMechanism2025, duRethinkingMemoryLLM2025}. While current agents implement these operations implicitly within LLM pipelines, treating long-term agent memory as a distinct data type raises a fundamental question: \textbf{Can modern database systems be extended to manage the long term memory?}

This tutorial aims to bridge the gap between the AI agent memory and database communities by:
\begin{itemize}[noitemsep, topsep=1pt, parsep=0pt, partopsep=0pt]
\item Presenting a Write-Maintain-Retrieve view of agent memory and comparing existing systems' works and costs.
\item Analyzing how knowledge graph, multi-model, spatiotemporal, probabilistic, and streaming databases can contribute to solving memory challenges.
\item Illustrating these ideas with two demo systems and identifying open research questions for memory-centric database systems.
\end{itemize}

This tutorial has not been presented at any other academic conference. We are not aware of any existing tutorial which focuses on long-term memory problems from database perspectives. There exist other tutorials that discuss agent memory through other perspectives, such as systematic diagnosis and benchmarking~\cite{akbarSystematicDiagnosisBenchmarking2026}, agentic frameworks~\cite{suLanguageAgentsFoundations2024, liuHyperbolicLearningStructured2026}, and software architecture perspectives~\cite{DASHDesigningDeveloping, vaidhyanathanSoftwareArchitectureAge2026}.

% \begin{itemize}
%   \item \textbf{Apache Flink:} \cite{carboneApacheFlinkStream2015}
%   \item \textbf{Apache Kafka:} \cite{krepsKafkaDistributedMessaging2011}
%   \item \textbf{Neo4j:} \cite{robinsonGraphDatabasesNew2015}
%   \item \textbf{MobilityDB:} \cite{zimanyiMobilityDBMobilityDatabase2020}
%   \item \textbf{Multi-model DB:} \cite{luMultimodelDatabasesNew2020}
%   \item \textbf{ProvSQL:} \cite{senellartProvSQLProvenanceProbability2018}
% \end{itemize}

\section{Agent Memory: A Workload-oriented View}

Agent memory is the mechanism an agent uses to write, store, manage, and retrieve historical experiences, intermediate operational states, and external knowledge, thereby guiding reasoning and decision-making in subsequent steps~\cite{zhangSurveyMemoryMechanism2025}. Existing taxonomies divide agent memory by temporal span into long-term and short-term memory~\cite{wuHumanMemoryAI2025a, zhoubianMemoryLargeLanguage2026}, by representational format into parametric and non-parametric memory, and by target audience into user-oriented personal memory and system memory for the agent's own operation. These taxonomies describe what an agent remembers and in what form. From a data management
perspective, we examine how information enters memory, how stored records evolve as new evidence arrives, and how the agent retrieves relevant records for the task at hand. We organize the following discussion around three stages of the long-term memory lifecycle: \emph{Write}, \emph{Maintain}, and \emph{Retrieve}.

\subsection{Write Stage}

The write stage turns incoming observations and experiences into storable, retrievable memory. That conversion is done by an LLM in most systems. In the literature,  A-Mem  system~\cite{xuAMemAgenticMemory2025} calls an LLM on each new interaction to extract attribute tuples and build memory cards, then asks the same model to revise the contextual descriptions and tags of similar existing cards. Another work Mem0~\cite{chhikaraMem0BuildingProductionReady2025} follows a similar pipeline, and its graph-based variant Mem0g incrementally updates the knowledge graph during ingestion. By organizing and updating memories at write
time, these systems allow later queries to search existing memory records without first extracting the same information from the original interactions.

The memory data are stored with various structures and databases. In particular, some systems use key-value (KV) and JSON structures~\cite{xuAMemAgenticMemory2025}; others store extracted nodes and edges in graph databases such as Neo4j~\cite{chhikaraMem0BuildingProductionReady2025, rasmussenZepTemporalKnowledge2025}. Recent works add a vector index layer~\cite{huEverMemOSSelfOrganizingMemory2026a, jiangJevMemSystemOneControlledAgentic2026} and others use a dedicated vector database (e.g. Faiss~\cite{zhaoExpeLLLMAgents2024}).

A buffer at the ingestion end reduces that cost. Instead of handling each message as it arrives, the system waits until the buffer reaches a threshold and then uses the LLM to process the batch~\cite{maWhatDeservesMemory2026, wangMIRIXMultiAgentMemory2025}.  HyperMem~\cite{yueHyperMemHypergraphMemory2026a} and EverMemOS~\cite{huEverMemOSSelfOrganizingMemory2026a} go further with streaming boundary detection and streaming topic aggregation. Other systems such as Zero-Mem defer all LLM calls to final answer generation, which lowers write latency~\cite{xiaoZeroMemZeroTokenMemory2026, yinDeferMemQueryTimeEvidence2026a}.

\subsection{Maintain Stage}

The maintenance stage reprocesses stored memory periodically or when their sizes exceed a predetermined threshold. In literature, Zep~\cite{rasmussenZepTemporalKnowledge2025} extracts entities and edges at write time, inserts them into an existing graph, and assigns new nodes to thematic communities based on their neighbors; a maintenance pass then runs graph algorithms to refresh those communities and regenerate summaries. MIRIX~\cite{wangMIRIXMultiAgentMemory2025} keeps agent identity and stable user profile information in a core memory component and, once that component passes a capacity threshold, rewrites it to compress the content with minimal loss of critical information.

Maintenance can run without an LLM. MemoryOS~\cite{kangMemoryOSAI2025a} and MemoryBank~\cite{zhongMemoryBankEnhancingLarge2024} score the importance of memories from access frequency and interaction timestamps, then evict or retain memories with lightweight calculations based on popularity or the Ebbinghaus forgetting curve.

In addition, maintenance can dynamically update time and space, the two dimensions that temporal and spatiotemporal databases are built around. For example, Zep~\cite{rasmussenZepTemporalKnowledge2025} uses a bi-temporal model that distinguishes transaction time from valid time to resolve conflicts between facts. MIRIX~\cite{wangMIRIXMultiAgentMemory2025} adds physical space on mobile devices. It uses episodic and procedural memory to learn users' daily routes, identify frequently visited places, and trigger contextual assistance in particular settings.

\subsection{Retrieve Stage}

The retrieval stage answers a query with LLM calls. The simplest method, used by A-Mem, matches query vectors against memory cards~\cite{xuAMemAgenticMemory2025}, where latency is low and predictable, but the retrieval depth is fixed, which limits multi-step questions.

For complex queries, several systems allow an LLM to decide how deep retrieval should go. Beyond vector and keyword search, EverMemOS~\cite{huEverMemOSSelfOrganizingMemory2026a} runs a pre-check before answer generation to see whether more evidence is needed. SimpleMem~\cite{liuSimpleMemEfficientLifelong2026} estimates query complexity to choose a retrieval scope; and SCM~\cite{wangSCMEnhancingLarge2026} decides whether memory activation is needed and how detailed the index should be. Such multi-turn retrieval improves recall on multi-hop questions.

Recent research focus on how to train small models or dedicated rerankers. For example, HAGE~\cite{jiangHAGEHarnessingAgentic2026} uses reinforcement learning to train a model that locates evidence in the memory graph. DeferMem~\cite{yinDeferMemQueryTimeEvidence2026a} trains an 8B base model with DistillPO for evidence selection and rewriting, and runs it before the primary LLM produces an answer. HyperMem~\cite{yueHyperMemHypergraphMemory2026a} calls a reranker for fine-grained ranking.

To answer a question using long-term memory, an agent must retrieve evidence that is both relevant to the question and reliable enough to support the answer. For example, a tentative statement may be relevant even when it has yet to be confirmed. A memory system can record a confidence estimate alongside each extracted claim~\cite{liMemOSMemoryOS2025a, rasmussenZepTemporalKnowledge2025}. A probabilistic database provides a framework for representing this uncertainty, revising estimates as new evidence arrives, and reasoning over multiple pieces of evidence. Estimates supplied by an LLM require calibration before they can be interpreted as probabilities.

%Answer quality depends on relevance and on trust. The systems above address relevance; for trust, some store LLM-estimated confidence or credibility in fact nodes~\cite{liMemOSMemoryOS2025a, rasmussenZepTemporalKnowledge2025}. Inferring, updating, and combining those estimates is what probabilistic databases do: they track uncertainty across updates.

%Where the work is placed decides where the cost is paid. Write-heavy designs keep queries fast and the architecture simple, but pay at ingestion, where an LLM error becomes a stored fact that retrieval inherits. Background maintenance lowers foreground latency and works over global context; its policy and recomputation can cost as much as the work it displaced. Retrieve-heavy designs either pay in query-time LLM calls, with latency tracking question difficulty, or invest in training and deploying a separate filter that bounds primary LLM calls while keeping evidence quality. Figure~\ref{fig:stage-db-mapping} maps each stage to the database technologies it demands.

\begin{figure}[t]
  \centering
  \includegraphics[width=0.97\linewidth]{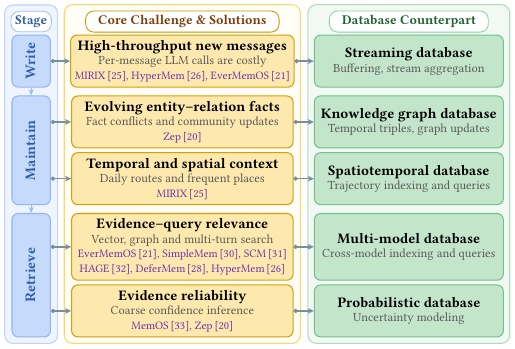}
  \caption{Mapping from the write, maintain, and retrieve stages of long-term agent memory to their core challenges, representative solutions, and corresponding database technologies.}
  \label{fig:stage-db-mapping}
  \nocite{wangMIRIXMultiAgentMemory2025}      % MIRIX
  \nocite{yueHyperMemHypergraphMemory2026a}  % HyperMem
  \nocite{huEverMemOSSelfOrganizingMemory2026a} % EverMemOS

  \nocite{chhikaraMem0BuildingProductionReady2025}
  \nocite{liuSimpleMemEfficientLifelong2026}   % SimpleMem
  \nocite{wangSCMEnhancingLarge2026}         % SCM
  \nocite{jiangHAGEHarnessingAgentic2026}    % HAGE
  \nocite{yinDeferMemQueryTimeEvidence2026a}  % DeferMem
  \nocite{liMemOSMemoryOS2025a} % MemOS

  \nocite{rasmussenZepTemporalKnowledge2025} % Zep
\end{figure}

% \begin{itemize}
%   \item \textbf{MIRIX:} \cite{wangMIRIXMultiAgentMemory2025}
%   \item \textbf{HyperMem:} \cite{yueHyperMemHypergraphMemory2026a}
%   \item \textbf{EverMemOS:} \cite{huEverMemOSSelfOrganizingMemory2026a}
%   \item \textbf{Mem0:} \cite{chhikaraMem0BuildingProductionReady2025}
%   \item \textbf{SimpleMem:} \cite{liuSimpleMemEfficientLifelong2026}
%   \item \textbf{SCM:} \cite{wangSCMEnhancingLarge2026}
%   \item \textbf{HAGE:} \cite{jiangHAGEHarnessingAgentic2026}
%   \item \textbf{DeferMem:} \cite{yinDeferMemQueryTimeEvidence2026a}
%   \item \textbf{MemOS:} \cite{liMemOSMemoryOS2025a}
%   \item \textbf{Zep:} \cite{rasmussenZepTemporalKnowledge2025}
% \end{itemize}

\section{Database Paradigms for the Memory Lifecycle}

%These demands correspond to established lines of database research. We review five such paradigms and how each can support agent memory.

Section II discusses the full Write-Maintain-Retrieve lifecycle of memory under continuous, interleaved dynamic workloads. Figure 2 summarizes the main challenges at each stage, along with representative database technologies that can support them. Building on this overview, this section examines how five database paradigms support operations across the three stages.

\noindent\textbf{Streaming Databases. }
Agent memory is not a static archive in real deployments. New facts arrive continuously, insertions interleave with retrievals, and the memory state evolves while the model is actively serving queries~\cite{neuromem}. Stream processing systems such as Apache Flink and Kafka Streams manage exactly this kind of unbounded, on-the-fly data under strict latency constraints~\cite{streamsurvey}. Streaming primitives map naturally onto core memory operations: sliding and tumbling windows support episodic consolidation. Time-to-live expiry policies implement principled forgetting analogous to the Ebbinghaus forgetting curve~\cite{zhongMemoryBankEnhancingLarge2024}; and stateful stream operators maintain  memory buckets, enabling scalable distributed management.

%\noindent\textbf{Knowledge Graph Databases.} Knowledge graphs (KGs) offer a natural substrate for long-term memory due to their ability to represent entities, relationships, and semantics. Temporal knowledge graphs (TKGs) store facts as time-stamped quadruples, enabling reasoning about the evolution of knowledge over time. However, existing graph-based memory systems focus on local operations, missing deeper entity links and failing to support multi-hop reasoning or semantic completion in long contexts. Hybrid architectures integrating KGs with vector databases and retrieval-augmented generation (RAG) are promising directions.

\noindent\textbf{Knowledge Graph Databases.}
Knowledge graphs (KGs) are well suited to representing long-term memories
because they explicitly encode entities and the types of relationships
between them~\cite{hoganKnowledgeGraphs2021}.
Temporal knowledge graphs extend this representation by associating facts
with time, commonly using quadruples of the form
\emph{(subject, relation, object, timestamp)}~\cite{caiTemporalKnowledgeGraphCompletion2023}.
In agent memory, 
HippoRAG2~\cite{gutierrezFromRAGtoMemory2025} combines dense retrieval
with graph-based ranking to connect evidence across passages for multi-hop
question answering. A challenge for long-running agents is to retrieve
temporally valid evidence across multiple hops while the graph is
continuously updated.

\noindent\textbf{Spatiotemporal Databases. }
Memory is inherently temporal and often spatial. Spatiotemporal databases provide efficient management of data evolving with respect to both space and time. For long-term memory, event-based and trajectory-oriented models align with the episodic nature of agent experience. Systems like ReMEmbR~\cite{anwarReMEmbRBuildingReasoning2025} build scalable long-horizon memory and reasoning for robots. Spatiotemporal knowledge graphs further address the challenge of modeling complex spatiotemporal information in graphs.

\noindent\textbf{Multi-Model Databases. }Multi-model databases manage documents, graphs, key-value pairs, time series, and vectors on one platform. Long-term memory can use all five: semantic vectors for embedding-based retrieval, graph structures for relational reasoning, time series for temporal sequences, documents for episodic memory, and key-value pairs for fast lookups. Integration examples like Cognee with
ArcadeDB~\cite{arcadedb2021} and SurrealDB~\cite{surrealdb2022} demonstrate the potential of unifying graphs and vectors in one engine. MemoriesDB~\cite{wardMemoriesDBTemporalSemanticRelationalDatabase2025} exemplifies a unified architecture, which is built atop PostgreSQL with pgvector, combining time-series, vector, and graph capabilities, where every memory is simultaneously a temporal event, a semantic vector, and a relational node.

\noindent\textbf{Probabilistic Databases. }
Long-term memory is uncertain, incomplete, conflicting, degraded, or associated with confidence scores. Probabilistic databases compactly encode a probability distribution over deterministic instances, enabling uncertainty representation and querying. The SPOT framework~\cite{grantResearchProbabilisticSpatiotemporal2013} handles spatiotemporal data with probability intervals, directly applicable to memory systems. Further research challenges include efficient probabilistic query evaluation, consistent answers under uncertainty, and temporal-probabilistic reasoning over evolving memories.

\section{Performance Evaluation and Benchmarking}
\label{sec:evaluation}

Evaluating long-term agent memory requires jointly assessing task effectiveness, memory-state evolution, and system efficiency. Following the Write-Maintain-Retrieve framework, this tutorial will distinguish four complementary levels for evaluation: 
(1)~\textbf{Task-level Evaluation:} Measures end-to-end task completion, cross-session reasoning, and appropriate abstention when context is absent or ambiguous; 
(2)~\textbf{Evidence-level Evaluation:} Assesses whether retrieval isolates relevant and temporally valid supporting subgraphs or chunks, decoupling retrieval quality from downstream generator hallucinations; 
(3)~\textbf{State-level Trajectory Evaluation:} Examines whether write-time updates cleanly resolve contradictions, background consolidation preserves provenance, and selective forgetting/TTL evictions suppress invalidated facts without degrading retained knowledge (judged relative to the query's temporal reference point); and 
(4)~\textbf{Workload-Centric Systems Evaluation:} Adopts a database-workload perspective to assess continuous operational behavior under dynamic streaming conditions, capturing write-ingestion latency, background compaction overhead, query latency under concurrency, storage footprint, and amortized compute costs (e.g., token usage and embedding calls during maintenance primitives) to expose the trade-offs between memory freshness, accuracy, and operational budget. Table~\ref{tab:memory_benchmarks} summarizes four representative benchmarks across the Write-Maintain-Retrieve lifecycle for the above four levels.

\begin{table*}[t]
    \centering
    \caption{Representative benchmarks and systems-level requirements for long-term memory evaluation.}
    \label{tab:memory_benchmarks}
    \footnotesize
    \renewcommand{\arraystretch}{1.05}
    \begin{tabular}{@{}p{0.15\textwidth}p{0.38\textwidth}p{0.41\textwidth}@{}}
        \hline
        \textbf{Benchmark} & \textbf{Evaluation Focus} & \textbf{Relevance to Memory Management \& Systems Gap} \\
        \hline
        LoCoMo~\cite{maharana2024locomo} & QA, event summarization, and multimodal dialogue over long horizons. & Retrieval and synthesis over extended contexts; lacks state mutation and background maintenance cost profiling. \\
        LongMemEval~\cite{wu2025longmemeval} & Information extraction, temporal reasoning, knowledge updates, and abstention. & Tests write-time updates and temporal validity; treats memory as a black box without measuring latency or storage footprint. \\
        Memora~\cite{uddin2026memora} & Temporal reasoning and personalized recommendation under evolving facts; FAMA metric. & Explicitly penalizes stale memories; lacks concurrent streaming ingestion and transactional rollback semantics. \\
        Workload-Centric Evaluation~\cite{qin2026mom} & Joint state-trajectory accuracy, write-read throughput (SLA), and token amortizations. & Evaluates full Write-Maintain-Retrieve lifecycle under continuous, interleaved dynamic workloads and resource constraints. \\
        \hline
    \end{tabular}
\end{table*}

% However, existing benchmarks evaluate memory primarily as static, batched snapshots. A database-workload perspective additionally demands evaluating continuous operational behavior under dynamic streaming conditions. Systems-level metrics must capture write-ingestion latency, background compaction/consolidation overhead, query latency under varying concurrency, and storage footprint. Crucially, benchmarks must account for monetary and compute amortizations—specifically embedding calls and token usage incurred during maintenance primitives—to expose the true trade-off between memory freshness, answer accuracy, and operational cost.

\section{Case Studies and System Demos}

In this tutorial, we will introduce and demonstrate two systems which manage long-term memory with various databases. In particular, PolyMemDB~\cite{wangPolyMemDBPolyglotDatabase2026a} develops a polyglot store to handle long-term memory, while P-Mem~\cite{qin2026mom}  handles the changing facts with graph structured storage.

\subsection{PolyMemDB}
\begin{figure}[htbp]
  \centering
  \includegraphics[width=\linewidth]{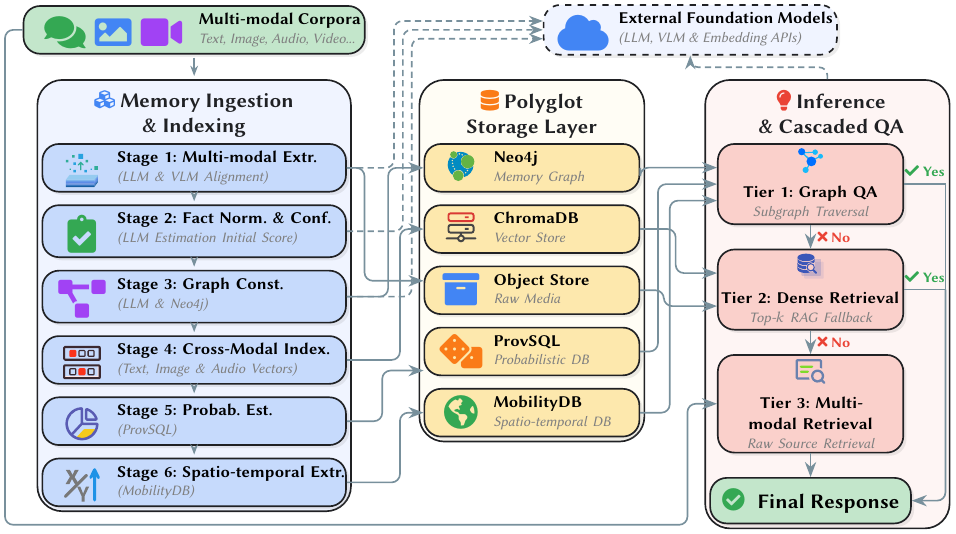}
  \caption{System architecture of PolyMemDB.}
  \label{fig:polymemdb_architecture}
\end{figure}

PolyMemDB~\cite{wangPolyMemDBPolyglotDatabase2026a} is a polyglot database system designed to manage long-term agent memory. As shown in Figure~\ref{fig:polymemdb_architecture}, PolyMemDB combines a graph database (Neo4j~\cite{robinsonGraphDatabasesNew2015}), a vector database (ChromaDB~\cite{chroma2023}), a spatiotemporal database (MobilityDB~\cite{zimanyiMobilityDBMobilityDatabase2020}), and a probabilistic database (ProvSQL~\cite{senellartProvSQLProvenanceProbability2018}). For maintenance, it extends semiring inference from probabilistic databases with exponential temporal decay and provenance chains to compute a net evidence reliability score, which resolves conflicting evidence from multiple sources.

\subsection{P-Mem: Provenance-Aware Memory State Management}

Managing changing facts in long-term agent memory presents a difficult trade-off: standard databases overwrite old facts and lose history, while raw logs keep everything but force the model to resolve conflicts at query time, which bloats the context window. P-Mem~\cite{qin2026mom} resolves conflicts at write time while still keeping the full history of changes. Specifically, P-Mem organizes memory as a graph: whenever a fact changes, rather than deleting the old record, it adds a new node and links it to the previous value it replaces, marks the latest nodes as active. During retrieval, the agent can read these active nodes directly without sifting through outdated records. P-Mem's graph design shrinks the retrieved context by roughly $4\times$ and eliminates query-time conflict resolution.

%despite an upfront extraction cost of about 150k tokens per multi-session history, it breaks even after roughly 70 queries.

\section{Research Opportunities and Open Challenges}

(1) \textbf{Shared semantics across memory stores.} PolyMemDB~\cite{wangPolyMemDBPolyglotDatabase2026a} combines graph, vector, spatiotemporal, and probabilistic stores in a single memory system. This architecture lets each engine support a different kind of query. The next challenge is to define what a memory update means across those engines. For example, if a claim is corrected in the graph while the vector index still returns its previous version, the system must specify which version a query can see.

(2)
\textbf{Correctness as memory evolves.} 
The existing works (e.g. Zep~\cite{rasmussenZepTemporalKnowledge2025} and P-Mem~\cite{qin2026mom}) can track the history of facts in a temporal knowledge graph, and retains superseded values and their provenance. However, an open challenge is to propagate a correction to every derived memory that depends on the corrected evidence. For example, suppose an agent records that a meeting moved from Monday to Tuesday and incorporates the change into a weekly summary. If the move was recorded in error, the system must revise the summary so that later queries do not return the wrong date.

%An open challenge is to preserve these capabilities when the system revises confidence estimates and compresses older records. 

(3) \textbf{Benchmarks for complicated concurrent scenarios.} LongMemEval \cite{wu2025longmemeval} tests whether an agent can use updated knowledge, and Memora \cite{uddin2026memora} penalizes answers that rely on obsolete information.  A next step is to evaluate how memory systems behave under concurrent queries, bursts of updates, and failures during maintenance.

%A research direction is to define what historical queries and corrections remain possible after compression, and to measure how much supporting evidence must be retained to provide those guarantees.

%(3) \textbf{Reliable stream processing for model-based updates.} Stream processing systems already offer mechanisms for handling out-of-order events and recovering operator state after failures [41]. Agent memory adds a complication because replaying an event can require another LLM call, which may extract a different claim from the same input. A memory system therefore needs to distinguish the original event from the model output and the update committed to memory. The research challenge is to provide these guarantees while keeping new observations available to queries with low delay.

%(2)~\textbf{Correctness of state trajectories}: how can databases support trajectory correctness with as-of queries, while updating LLM-estimated confidence and retaining provenance under lossy compression? (3)~\textbf{Stream-native memory management}: how can memory systems adapt continuous querying, windowed aggregation, and fault-tolerant state management from stream processing to memory ingestion at low latency and high throughput? and (4)~\textbf{Benchmarks for sustained operation}: how should benchmarks evaluate long-term memory under dynamic workloads by varying update and query arrival rates, accounting for LLM calls, tokens, and storage, and scoring correctness at the state level?

\section{Tutorial Outline}

The length of this tutorial is 3 hours (with a 10-minute break) with four parts: 
(1) \textbf{AI agent foundations and the database workload view} (45 min), covering the memory lifecycle and mapping systems across stages; 
(2) \textbf{Database paradigms} (55 min), examining knowledge graph, multi-model, spatiotemporal, probabilistic, and streaming engines; 
(3) \textbf{Evaluation and cases} (35 min), discussing evaluation levels and systems like PolyMemDB and P-Mem; and 
(4) \textbf{Open challenges and QA discussion} (35 min), outlining future research directions. The tutorial targets database researchers, AI/ML practitioners, and system builders. The familiarity with LLMs is helpful but not required.

\section{Short Biographies}

\textbf{Yu Wang} is a PhD candidate at the University of Helsinki. His research interests lie at the intersection of databases and AI agents.

\textbf{Bowen Qin} is a PhD student from National University of Singapore (NUS). His research interests include agent memory, agent system design and evaluation.

\textbf{Xinle Wu} is a Postdoctoral Research Fellow at NUS. His research interests include agent memory, multi-agent systems, and LLM post-training.

\textbf{Yao Lu} is an Assistant Professor at National University of Singapore. His research spans agent infrastructures, knowledge engineering, and auto discovery in scientific applications. 

\textbf{Jiaheng Lu} is a Professor at the University of Helsinki. His research interests focus on databases and quantum computing. He has written four books and more than 140 journal and conference papers published in SIGMOD, VLDB, TODS, TKDE, etc.

\bibliographystyle{IEEEtran} 
\bibliography{ref}

\end{document}